\documentclass[11pt]{article}

\usepackage[margin=1in]{geometry}
\usepackage{amsmath,amssymb,amsthm}
\usepackage{booktabs}
\usepackage{float}
\usepackage[font=footnotesize]{caption}
\usepackage[hidelinks]{hyperref}

\newtheorem{theorem}{Theorem}[section]
\newtheorem{proposition}[theorem]{Proposition}
\newtheorem{lemma}[theorem]{Lemma}
\newtheorem{corollary}[theorem]{Corollary}

\newcommand{\Th}{T}
\newcommand{\Tz}{T_{0}}
\newcommand{\dd}{\,\mathrm{d}}
\newcommand{\Cov}{\operatorname{Cov}}

\newcommand{\psia}{\psi_{\alpha}}

\title{Sharp exergy-correction bounds for selective absorbers\\
under linear allocation}
\author{Chakshu Gupta\\[2pt]
  {\small College of Computing, Georgia Institute of Technology}\\
  {\small \texttt{cgupta65@gatech.edu}}}
\date{}

\begin{document}
\maketitle

\begin{abstract}
For a complete blackbody source in a cooler environment, the fraction of
thermal radiation's energy convertible to work is given by the Petela factor.
A converter that absorbs only part of the incident spectrum should be
measured not against this full-spectrum factor but against the exergy
fraction of the radiation it actually absorbs.
Under a linear allocation of incident energy and exergy at each frequency,
the difference between these two fractions is an energy-weighted covariance
between the absorptance and the per-frequency exergy fraction, divided by
the mean absorptance. For a three-region absorber that absorbs a fraction of
radiation below a threshold frequency, all radiation in a finite band above
the threshold, and none beyond, the covariance is affine in the sub-gap
absorption fraction. A closed-form threshold determines the sign of the
benchmark difference. For every absorption profile with positive absorbed
energy, this difference lies between two sharp bounds depending only on the
source and environment temperatures.
Whether real converters realize the linear-allocation assumption, and how to
classify the sign otherwise, remain open.
\end{abstract}

\noindent Keywords. Thermal radiation; exergy; spectral selectivity;
thermophotovoltaics; second-law efficiency; linear allocation.

\section{Introduction}

The exergy fraction of thermal radiation is the fraction of its energy
convertible to work. For a complete blackbody source at temperature $\Th$ in an environment
at temperature $\Tz$, this fraction has a known closed form, the Petela factor
$\psi(r) = 1 - \tfrac{4}{3}r + \tfrac{1}{3}r^4$ with $r = \Tz/\Th$~\cite{Petela1964}.
The second-law efficiency of a radiative converter is conventionally defined
as its first-law efficiency divided by $\psi$~\cite{LaPotin2022,Burger2020}.
For the comparison here, first-law efficiency means work output divided by
allocated absorbed radiation energy. The work output and this energy input
are held fixed when comparing the two exergy factors.
Real converters absorb only part of the incident spectrum, and $\psi$ need not
equal the exergy fraction of what they actually absorb. Prior work has
expressed $\psi$ as the Planck-weighted integral of a per-frequency exergy
fraction~\cite{Karlsson1982}, extended the exergy formalism to diluted thermal
radiation~\cite{LandsbergTonge1979}, and formulated it for arbitrary source
spectra~\cite{Wright2002}. None of these treatments determines the sign or
magnitude of the difference between $\psi$ and the correct absorbed-spectrum
benchmark for a fixed absorption profile, or supplies a closed threshold that
identifies its sign for a finite-band profile. A sign criterion would avoid
repeating spectral integrations as the sub-gap absorptance varies, while
keeping the temperature ratio and absorbing band fixed.

This paper closes that gap under a linear allocation assumption. At each
frequency, the fraction of incident exergy absorbed is taken to equal the
fraction of incident energy absorbed, and this common fraction is denoted
$\alpha$. Under this allocation, the exergy fraction of the absorbed
spectrum minus $\psi$ equals the incident-energy-weighted covariance
between $\alpha$ and the per-frequency exergy fraction, divided by the
mean absorptance
(Equation~\ref{eq:covariance}). For a three-region profile that absorbs
a fraction $a$ below a threshold frequency, all radiation across a finite band
immediately above the threshold, and none beyond, this covariance is affine
in $a$, and its unique zero is a closed-form threshold that decides whether
$\psi$ exceeds, equals, or falls short of the absorbed-spectrum benchmark
(Theorem~\ref{thm:classification}). For every absorption profile with positive
absorbed energy, the correction under this allocation is bracketed by two
sharp bounds that depend only on $\Th$ and $\Tz$
(Proposition~\ref{prop:sharpbounds}). An ideal step that rejects all radiation
below a bandgap and absorbs everything above it, evaluated at four
temperature--bandgap pairs from two published sources, gives an
absorbed-spectrum benchmark exceeding $\psi$ by 2.37--5.28\%
(Table~\ref{tab:application}). These are evaluations of the model at the
tabulated pairs, not corrections reconstructed from measured device spectra.
The binary step contains no fractional absorption; results for profiles that
partially absorb a frequency remain conditional on linear allocation, and
identifying either kind of profile with a physical device still requires an
appropriate source spectrum and system boundary.

\section{Covariance identity}
\label{sec:convention}

Let $\Th$ be the source temperature and $\Tz<\Th$ the environment temperature,
and $r=\Tz/\Th\in(0,1)$ the temperature ratio. For angular frequency $\omega$,
the dimensionless frequency $x=\hbar\omega/(k_{\mathrm B}\Th)$ is the photon
energy $\hbar\omega$ in units of the thermal scale $k_{\mathrm B}\Th$, with
$\hbar$ and $k_{\mathrm B}$ the reduced Planck and Boltzmann constants. In
this variable, the incident blackbody spectral energy density is Planck's
$w(x)=x^3 n_h(x)$, with $n_h(x)=(e^x-1)^{-1}$ the Bose--Einstein distribution.
Its overall physical prefactor cancels in every ratio below and is dropped.
At each frequency $x$, the exergy-to-energy ratio of the same radiation
against the environment at $\Tz$~\cite[eq.~(11)]{Karlsson1982} is
\begin{equation}
 f(x)=1-r-r\int_1^{1/r}\frac{e^x-1}{e^{tx}-1}\dd t.
\label{eq:modeintegral}
\end{equation}
The ratio $f$ is strictly increasing on $(0,\infty)$, with limits
\begin{equation}
 \lim_{x\to0^+}f(x)=1-r+r\ln r,
 \qquad
 \lim_{x\to\infty}f(x)=1-r.
\label{eq:mode-limits}
\end{equation}
The Petela factor $\psi$ is the average of $f$ over the blackbody spectrum
weighted by $w$. It was first derived from a piston-cylinder
argument~\cite{Petela1964} and later evaluated in closed form as a
Planck-weighted integral~\cite{Karlsson1982}.

A real converter absorbs only a subspectrum. Its per-frequency absorption
fraction is represented by an admissible absorptance, a measurable function
$\alpha:[0,\infty)\to[0,1]$ with
$\int_0^\infty\alpha(x)w(x)\dd x>0$ so that the denominator below is positive.
Under linear allocation, $\alpha(x)$ is simultaneously the incident-energy
and incident-exergy fraction at each frequency, and the absorbed-spectrum
benchmark is
\begin{equation}
 \psia=\frac{\int_0^\infty \alpha(x)w(x)f(x)\dd x}
             {\int_0^\infty \alpha(x)w(x)\dd x}.
\label{eq:selectedmean}
\end{equation}
This specifies the input allocation, not a physical attenuation law for $n_h$.
For functions $h_1,h_2$ such that $h_1$, $h_2$, and $h_1h_2$ are
$w$-integrable, the $w$-weighted mean and covariance are
\begin{equation*}
 \langle h\rangle_w
 =\frac{\int_0^\infty w(x)h(x)\dd x}{\int_0^\infty w(x)\dd x},
 \qquad
 \Cov_w(h_1,h_2)
 =\langle h_1 h_2\rangle_w-\langle h_1\rangle_w\langle h_2\rangle_w.
\end{equation*}
Then $\psi=\langle f\rangle_w$ and
$\psia=\langle\alpha f\rangle_w/\langle\alpha\rangle_w$, and subtracting gives
\begin{equation}
 \psia-\psi
 =\frac{\Cov_w(\alpha,f)}{\langle\alpha\rangle_w}.
\label{eq:covariance}
\end{equation}
Section~\ref{sec:family} evaluates $\Cov_w(\alpha,f)$ on a three-region
absorption profile, giving a closed-form threshold for the sign of
$\psia-\psi$.

\section{Finite-band classification}
\label{sec:family}

Let $x_g>0$ be the gap frequency at which the absorbing band starts and
$W_d>0$ its bandwidth. A finite-band absorber captures every photon in the
band $G=[x_g,x_g+W_d)$, absorbs a fraction $a\in[0,1]$ of photons in the
sub-gap $B=[0,x_g)$, and transmits everything above the band. The above-gap
region $A=[x_g,\infty)$ contains $G$ together with the transmitted tail. The
absorptance is
\begin{equation*}
 \alpha_{a,x_g,W_d}(x)=
 \begin{cases}
 a, & x\in B,\\
 1, & x\in G,\\
 0, & x\ge x_g+W_d,
 \end{cases}
\end{equation*}
Under the Planck spectrum $w$ from Section~\ref{sec:convention}, for a set
$S$, the $w$-mass and $w$-weighted mean of $f$ are
\begin{equation*}
 M(S)=\int_S w(x)\dd x,
 \qquad
 \overline f(S)=\int_S w(x)f(x)\dd x/M(S).
\end{equation*}
The total spectral $w$-mass is $W_{\mathrm{total}}=M(B)+M(A)$. By the
covariance identity of Section~\ref{sec:convention}, the Petela error's sign
is that of $\Cov_w(\alpha_{a,x_g,W_d},f)$; for the finite-band family, this
covariance involves two derived quantities. The first, $P$, is the excess of
the fully absorbed band's mean exergy over $\psi$, weighted by the band's
$w$-mass. The second, $Q$, is the mass-weighted separation between the
sub-gap and the above-gap region; it is positive by strict increase of $f$.
Explicitly,
\begin{equation*}
 P=M(G)\bigl(\overline f(G)-\psi\bigr),
 \qquad
 Q=M(B)M(A)\bigl(\overline f(A)-\overline f(B)\bigr)/W_{\mathrm{total}}.
\end{equation*}
For fixed $r$, $x_g$, and $W_d$, the coefficients $P$ and $Q$ are independent
of $a$. Their spectral integrals can be evaluated once and reused as $a$
varies.

\begin{theorem}[Finite-band branch classification]
\label{thm:classification}
The covariance is affine and strictly decreasing in $a$, with unique zero at
$a^*=P/Q$. The Petela error $\psia-\psi$ is positive when $a<a^*$, zero when
$a=a^*$, and negative when $a>a^*$. Equality within the finite-band family is
attained if and only if $a^*\in[0,1]$, at $a=a^*$.
\end{theorem}

\begin{proof}
Since $B$ and $A$ partition the spectrum, $\psi W_{\mathrm{total}}=N(B)+N(A)$,
where $N(S)=M(S)\overline f(S)$. Substituting $\alpha_{a,x_g,W_d}$ into
$\Cov_w=\langle\alpha f\rangle_w-\langle\alpha\rangle_w\psi$ and collecting
powers of $a$ gives
\begin{equation}
 \Cov_w(\alpha_{a,x_g,W_d},f)=\frac{P-aQ}{W_{\mathrm{total}}}.
\label{eq:affine}
\end{equation}
This covariance is affine and, since $Q>0$, strictly decreasing in $a$. The
denominator $aM(B)+M(G)$ is positive since $W_d>0$, so the covariance
identity of Section~\ref{sec:convention} gives
$\psia-\psi=(P-aQ)/(aM(B)+M(G))=Q(a^*-a)/(aM(B)+M(G))$. Since both $Q$ and
the denominator are positive, this has the sign of $a^*-a$.
\end{proof}

\begin{corollary}[$a^*<1$]
\label{cor:atone}
For every $x_g,W_d>0$, $\psi_{\alpha_{1,x_g,W_d}}<\psi$; equivalently,
$a^*<1$ whenever $a^*\in[0,1]$.
\end{corollary}

\begin{proof}
At $a=1$, the absorptance is $\mathbf 1_{[0,x_g+W_d)}$, so
$\psia=\overline f([0,x_g+W_d))$. By strict increase of $f$, every $f$-value
on the excluded tail $[x_g+W_d,\infty)$ exceeds every $f$-value on the
retained region $[0,x_g+W_d)$. Enlarging the averaging domain to the full
support $[0,\infty)$ therefore strictly raises the mean, giving
$\psi=\overline f([0,\infty))>\psia$.
\end{proof}

\section{Universal bounds}
\label{sec:bounds}

Strict monotonicity of $f$ gave Corollary~\ref{cor:atone}'s bound at $a=1$;
the same fact yields bounds on $\psia$ valid for every admissible $\alpha$.

\begin{proposition}[Sharp universal bounds]
\label{prop:sharpbounds}
For $0<r<1$ and every admissible absorptance $\alpha$, the Petela benchmark
satisfies
\begin{equation}
 1-r+r\ln r<\psia<1-r.
\label{eq:bound}
\end{equation}
The two bounds are the infimum and supremum of $\psia$ over admissible
$\alpha$, and neither is attained.
\end{proposition}

\begin{proof}
By Equation~\ref{eq:mode-limits}, $\lim_{x\to 0^+}f(x)=1-r+r\ln r$ and
$\lim_{x\to\infty}f(x)=1-r$. Since $f$ is strictly increasing on the open
interval $(0,\infty)$, these limits are the unattained infimum and supremum
of $f$, so $f(x)\in(1-r+r\ln r,1-r)$ for every $x>0$. The Petela benchmark
$\psia=\langle\alpha f\rangle_w/\langle\alpha\rangle_w$ is a weighted mean of
these values with positive total $w$-mass and therefore lies strictly in the
same interval. For sharpness, the characteristic functions
$\alpha_\delta=\mathbf 1_{[0,\delta]}$ and $\alpha_L=\mathbf 1_{[L,L+1]}$ are
admissible for every $\delta,L>0$ since $\int\alpha w\dd x$ is positive and
finite, and their Petela benchmarks satisfy
\begin{equation*}
 \psi_{\alpha_\delta}\to 1-r+r\ln r \text{ as } \delta\to 0^+,
 \qquad
 \psi_{\alpha_L}\to 1-r \text{ as } L\to\infty.
\end{equation*}
\end{proof}

Theorem~\ref{thm:classification} classifies the parametric family
$\alpha_{a,x_g,W_d}$. A support condition can also establish the positive
branch for more general absorptances.

\begin{lemma}[Positive branch criterion]
\label{lem:support}
Let $x_g>0$ and let $\alpha$ be admissible with support in $[x_g,\infty)$.
If $f(x_g)>\psi$, then $\psia>\psi$.
\end{lemma}

\begin{proof}
Support in $[x_g,\infty)$ and Lebesgue-nullity of $\{x_g\}$ reduce
$\int\alpha w\dd x$ to $\int_{(x_g,\infty)}\alpha w\dd x$, which admissibility
makes positive and finite. Admissibility also gives $\alpha\ge 0$, and strict
monotonicity of $f$ gives $f(x)>f(x_g)$ on $(x_g,\infty)$, so
$\int\alpha(f-f(x_g))w\dd x>0$. Dividing by $\int\alpha w\dd x$ gives
$\psia>f(x_g)>\psi$.
\end{proof}

The four model evaluations in Table~\ref{tab:application} use the ideal
above-gap step $\alpha=\mathbf 1_{[x_g,\infty)}$, with
$x_g=E_g/(k_{\mathrm B}\Th)$. At each tabulated temperature--bandgap pair,
$f(x_g)>\psi$, so Lemma~\ref{lem:support} places every row in the
$\psia>\psi$ branch. The last column quantifies the resulting overstatement
of second-law efficiency.

\begin{table}[H]
\centering
\begin{tabular}{lrrrrr}
\toprule
row & $\Th$ (K) & $E_g$ (eV) & $\psi$ & $\psia$ & overstatement \\
\midrule
1.4/1.2 eV tandem~\cite{LaPotin2022} & 2673 & 1.20 & 0.8513 & 0.8715 & 2.37\% \\
1.2/1.0 eV tandem~\cite{LaPotin2022} & 2400 & 1.00 & 0.8344 & 0.8558 & 2.56\% \\
LM-InGaAs~\cite{Burger2020} & 1480 & 0.75 & 0.7319 & 0.7706 & 5.28\% \\
Si~\cite{Burger2020} & 2300 & 1.12 & 0.8273 & 0.8518 & 2.97\% \\
\bottomrule
\end{tabular}
\caption{Full-spectrum Petela factor $\psi$ versus the absorbed-spectrum
benchmark $\psia$ under the ideal above-gap step at $\Tz=298.15$ K.
The last column is
$100(\psia-\psi)/\psi$, the percent overstatement of second-law efficiency
$\eta_{\mathrm I}/\psi$ over $\eta_{\mathrm I}/\psia$ for a common first-law
efficiency normalized to allocated absorbed energy.}
\label{tab:application}
\end{table}

The four rows are numerical consequences of Lemma~\ref{lem:support}, not new
measurements. The LM-InGaAs row at 1480 K, the lowest source temperature in
the table, shows the largest correction of 5.28\%. At a fixed bandgap,
lower source temperatures place a larger fraction of the full-spectrum
weight below the bandgap, where the ideal step discards it.

\section{Discussion}
\label{sec:discussion}

The finite-band covariance formula and threshold were checked numerically on
a 45-member double-precision grid.\footnote{\url{https://github.com/ChakshuGupta13/lab/tree/main/energy/gupta2026exergy}}
The grid spans $\Th\in\{1000,1480,2673\}$ K,
$x_g\in\{10^{-6},0.5,2,5.21,12\}$, $W_d\in\{0.5,3,40\}$, and
$\Tz=298.15$ K. At each grid member, six sub-gap absorptances
$a\in\{0,0.07,0.25,0.5,0.75,1\}$ give 270 covariance comparisons.
The affine formula agrees with an independently evaluated covariance with
worst absolute discrepancy $1.85\times 10^{-14}$. The full-spectrum mean
matches the Petela factor at the three temperatures, and 15 numerically
resolvable interior thresholds agree with bisection with worst absolute
discrepancy $7.83\times 10^{-12}$. In a separate
21-point sweep of $a\in[0,1]$, 75 of 945 sampled covariance magnitudes are
at most $10^{-13}$ and are reported as numerically unresolved.

Prior treatments do not compute the sign or magnitude of the correction
under a fixed absorption profile. The framework was set up in stages:
the whole-spectrum reference~\cite{Petela1964}, the per-mode quality
factor and its Planck-weighted mean $\psi$~\cite{Karlsson1982}, diluted
radiation and its nonlinear entropy correction~\cite{LandsbergTonge1979},
and the exergy flux of arbitrary spectra~\cite{Wright2002}. These
treatments work with entropy conventions on arbitrary spectra, not with
a fixed finite-band absorber. Later applied work uses different
objects: band-limited radiation integrals~\cite{Badescu2008},
incident-normalised work-efficiency factors that replace
$\psia$~\cite{Badescu2022,Badescu2023}, Carnot-based efficiencies for
selective coatings~\cite{Hu2013}, and equivalent-temperature
approximations for non-blackbody radiation~\cite{ShanCheng2026}. The
closed sub-gap threshold in Theorem~\ref{thm:classification} does not
appear in these treatments.

The finite-band classification is conditional on the linear-allocation
convention of Equation~\ref{eq:selectedmean}. A physical absorber that attenuates
an occupation number is not generally linear in that attenuation factor
for entropy, and non-blackbody radiation conversion has been argued to
be inherently irreversible~\cite{Wright2002}. The theorem also does not
cover angular or polarization correlations or frequency-dependent
reflection coupled to re-emission. These require a separate entropy and
boundary model. An admissible measured absorptance outside the finite-band
family remains covered by the covariance identity and universal bounds under
the stated allocation, but not by Theorem~\ref{thm:classification}.

When first-law efficiency is normalized to allocated absorbed energy, the
corresponding second-law efficiency uses $\psia$ rather than $\psi$ under
the stated allocation. On the four
rows of Table~\ref{tab:application}, $\psia$ exceeds $\psi$ by
2.37--5.28\%, so a reported second-law efficiency computed against $\psi$
overstates the corrected value by the same amount. The correction does
not certify the physical allocation, and it does not replace
device-level accounting of reflected, re-emitted, or parasitic fluxes.

\section{Conclusion}

Under linear incident-energy allocation, the exergy factor for converting an
absorbed-energy-normalized first-law efficiency to second-law efficiency is
$\psia$, a weighted mean of the per-mode quality factor over the absorbed
spectrum. It differs from the
full-spectrum Petela factor by an energy-weighted covariance divided by the
mean absorptance. The covariance's sign is decidable in closed form for the
finite-band family. A single closed
threshold $a^*(x_g,W_d)$ in the sub-gap absorptance selects the positive,
zero, or negative branch. For every admissible absorptance, $\psia$ lies
strictly in the open interval $(1-r+r\ln r,\, 1-r)$, and both endpoints are
unattained. On four thermophotovoltaic model rows, the correction is
2.37--5.28\%. Whether a real selective absorber realises linear allocation
is a physical question outside the scope of this paper. Extending the sign
classification to profiles that attenuate an occupation number requires an
additional entropy model.

\section*{Declarations}

This research received no external funding.
This analytical and numerical study did not require ethical approval or
participant consent. The numerical verification code and fixed model
parameters are available at
\url{https://github.com/ChakshuGupta13/lab/tree/main/energy/gupta2026exergy}.
GitHub Copilot was used to assist with manuscript drafting and editing and
preparation of the numerical verification code. The author takes responsibility
for all content.

\section*{Conflicts of Interest}

The author declares no conflicts of interest.

\bibliographystyle{alpha}
\bibliography{references}

\end{document}